\documentclass[reprint,showpacs,preprintnumbers,amsmath,amssymb]{revtex4-2}

\usepackage{upgreek}
\usepackage{graphicx}
\usepackage{amsmath}
\usepackage{amssymb}
\usepackage{physics}
\usepackage{comment}

\newcommand{\beq}{\begin{equation}}
\newcommand{\eeq}{\end{equation}}
\newcommand{\bea}{\begin{eqnarray}}
\newcommand{\eea}{\end{eqnarray}}

\begin{document}

\title{Analytical study of the Berry curvature and the atomic orbital angular momentum \\ in tight binding models}
\author{Vittorio Basso}
\email{v.basso@inrim.it}
\author{Adriano Di Pietro}
\author{Alessandro Sola}
\affiliation{Istituto Nazionale di Ricerca Metrologica, Strada delle Cacce 91, 10135, Torino, Italy}

\begin{abstract}
We compute the Berry curvature $\Omega$, the related band orbital angular momentum $L_b$ and the atomic orbital angular momentum $L_a$ in a two band tight binding model with $d_{\pm}$ atomic orbitals with the same spin $m_s$ =-1/2 (majority electrons) on FCC and BCC lattices. The study reveals that the band angular momentum $L_b$, which is a central quantity in transverse transport phenomena, is maximized at a specific ratio between the spin orbit and the bonding strength independently of the specific lattice. Furthermore, we show how the Berry curvature and the atomic orbital momentum coexist in the same specific regions of the Brillouin zone and how both $L_a$ and $L_b$ follow Hund's rule, i.e. states satisfying the spin orbit coupling are at lower energy. This result introduces additional features to consider when maximizing transverse transport effects by electronic band structure tailoring.
\end{abstract}

\maketitle

\section{Introduction}
\label{}

The Berry curvature of Bloch bands is an intrinsic property of metallic and insulating systems that has recently emerged as the key factor determining several physical effects such as: the spontaneous (also called anomalous) Hall and Nernst effects of ferromagnets \cite{Kontani-2007, Weischenberg-2013}, the quantum spontaneous Hall effect \cite{Chang-2023}, the orbital contribution to the magnetization \cite{Shi-2007, Chen-2026} and the spin Hall effect in metals \cite{Sinova-2015}. The results obtained by computing the anomalous Hall and Nernst conductivity by DFT are in good agreement with experiments \cite{Kontani-2007, Weischenberg-2013}, however the general trends of the behavior and the possible directions for the optimization of the effects by electronic band structure tailoring are still missing \cite{Basso-2026}. The open point is the lack of the comprehension of the delicate interplay between spin orbit interaction and bonding between electrons that gives rise to a non zero Berry curvature and possibly to a topological band structure. 

This work is inspired by the observation that the same ingredients giving rise to the Berry curvature (the balance between spin orbit and bonding strength) also give rise to the atomic orbital angular momentum $l_a$. To get some insights into this interplay we employ tight binding models using, as a base for the electronic state, only two atomic orbitals with orbital angular momentum $m_l = \pm 1$ and with the same spin $m_s$ =-1/2 (majority electrons). The bonding between atomic orbitals gives rise to the quenching (cancellation) of the atomic orbital angular momentum along the spin quantization axis $z$, while the spin orbit interaction favors the unquenching of the orbitals. $l_a$ is expected to increase monotonically as we increase the spin orbit strength. It is therefore interesting to understand which the behavior of the Berry curvature in the same situation. To study this second case we introduce the band orbital momentum $l_b$ whose density $\mathcal{D}_{b}$ is the Fermi volume integral of the Berry curvature. 

As representative examples we consider transition metals and compute $d_{\pm 1}$ electrons on the FCC and BCC lattices. This simplifying assumption is justified in transition metals with $d$ electrons because the crystal field energy term $\Delta \epsilon_{cf}$ produces a splitting between $d$ orbitals with different symmetry: the $e_g$-type ($d_{3z^2-r^2}$ and $d_{x^2-y^2}$) and $t_{2g}$-type ($d_{xy}$, $d_{yz}$, $d_{zx}$). The hybridization between the three $t_{2g}$ orbitals can still produce partial unquenching then preserving an orbital angular momentum ($m_l = \pm1$) \cite{Brooks-1940}. If we limit to take a specific direction for the spin, say the $z$ axis, we have only two relevant quenched orbitals, $d_{yz}$ and $d_{zx}$ or the corresponding two unquenched ones, $d_{+}$ and $d_{-}$. We therefore limit to take only two unquenched orbitals and apply the spin-orbit splitting, $\epsilon_{soc}$, to them.

With only two orbitals we are able to derive analytic expressions for both the Berry curvature and the orbital angular momentum \cite{Basso-2026, Burgos-2024, Graf-2021}. We evidence the presence of the band orbital angular momentum in the same regions of the Brillouin zone in which the atomic unquenched contribution is found. As a main result we find that the Berry curvature and the band angular momentum display a maximum when the spin orbit coupling is changed. This fact can be the basis of recipes for the possible maximization of the transverse transport effects by electronic band structure tailoring.

\section{Atomic and band orbital momentum}

In the last few years it has become evident that the orbital angular momentum of Bloch electrons is the sum of two contributions \cite{Xiao-2007,Ceresoli-2010}. The first contribution, $\mathbf{l}_a$, has its origin in the unquenched angular momentum of atomic orbital. It is spatially localized at the atomic sites and is the classical contribution related to the presence of magnetic anisotropy of ferromagnet \cite{Brooks-1940}. The second contribution, $\mathbf{l}_b$, the band component, has been identified more recently. It is associated to the Bloch electron as a wavepacket and is caused by the Berry curvature vector $\boldsymbol{\Omega}_n$ of the band \cite{Xiao-2007, Ceresoli-2010, Thonhauser-2011, Lopez-2012, Vanderbilt-2018, Aryasetiawan-2019, Dowinton-2022, Burgos-2024, Lee-2026}. The Berry curvature (with unit m$^2$) is a vector field defined as the curl in the reciprocal space $\mathbf{\Omega}_n = \partial_{\mathbf{k}} \times \boldsymbol{r}_n$ of the displacement $\boldsymbol{r}_{n} = i \bra{u_n} \ket{\partial_{\mathbf{k}} u_n}$ (with unit m, often called connection $\boldsymbol{\mathcal{A}}_n$ in the literature) where $\ket{u_n}$ is the periodic part of the Bloch state. It is temping to interpret the vector $\boldsymbol{r}_n$ as the displacement of the Bloch wavepacket from its the center of mass, and to define the band angular momentum as $\mathbf{l}_{b,n} = \boldsymbol{r}_n \times (m_e \mathbf{v}_g)$. However one must recall that $\boldsymbol{r}_n$ is a gauge dependent quantity and therefore not physically observable. Instead, the curvature $\boldsymbol{\Omega}_n$ is gauge independent and one can imagine that just like a magnetic field in the real space causes curved electron trajectories, a Berry curvature in the reciprocal space gives rise to the non local contribution to the orbital angular momentum. While we cannot observe the $\mathbf{l}_b$ associated to a specific point of the Brillouin zone, we can indeed have physical observable depending on integrals of $\mathbf{l}_b$ along paths in $\mathbf{k}$ space producing a gauge independent result. One example is given by the transverse conductivities of the spontaneous Hall or of the spin Hall effects \cite{Basso-2026}. It can be shown that the spontaneous transverse conductivity is directly related to the density (as a function of the Fermi energy) of the band orbital angular momentum $\boldsymbol{\mathcal{D}}_{b}$ by the expression

\beq
\boldsymbol{\sigma}_s = \left( \frac{e^2}{h} \right) \frac{h}{m_e} \boldsymbol{\mathcal{D}}_{b}
\label{EQ:sigmas2}
\eeq

\noindent where $(e^2/h) \simeq 38.7\cdot 10^{-6} \, \Omega^{-1}$ is the conductance constant. The density $\boldsymbol{\mathcal{D}}_{b}$ is given by the Fermi volume integral of the gauge invariant Berry curvature

\beq
\boldsymbol{\mathcal{D}}_{b}= - \frac{m_e}{h} \frac{1}{(2\pi)^2} \sum_{n} \int_{v_F} \boldsymbol{\Omega}_n d^3k\, . 
\label{EQ:Dbdefinitionwithvolume}
\eeq

\noindent where the sum with index $n$ runs over all the filled bands and $v_F$ is the Fermi volume. The previous Fermi volume integral can also be expressed as a Fermi surface integral

\beq
\boldsymbol{\mathcal{D}}_{b} = \frac{1}{(2\pi)^3} \sum_{n} \int_{\Sigma_F} \mathbf{l}_{b,n} \,\frac{1}{\hslash v_g}  d^2k \, . 
\label{EQ:Dbdefinition}
\eeq

\noindent ($\Sigma_F$ is the Fermi surface and $v_g$ of the amplitude of the group velocity) of the gauge dependent quantity 

\beq
\mathbf{l}_{b,n} = \boldsymbol{r}_n \times (m_e \mathbf{v}_g)\, ,
\eeq

\noindent where $m_e$ is the mass of the electron and $\mathbf{v}_g$ its group velocity. The previous expression is the definition of the gauge dependent $\mathbf{l}_{b,n}$. As $\boldsymbol{\mathcal{D}}_{b} = \left.\partial\mathbf{L}_b/\partial \epsilon\right|_{F}$, the volume density of the band orbital angular momentum is given by 

\beq
\mathbf{L}_b = \int_{-\infty}^{\mu} \left(   \frac{1}{(2\pi)^3} \sum_{n} \int_{\Sigma_F} \mathbf{l}_{b,n} \,\frac{1}{\hslash v_g}  d^2k \right) d\epsilon \, .
\label{EQ:Fermiint2}
\eeq

\noindent where $\mu$ is the Fermi level. By making an integration by parts we can also equivalently write $\mathbf{l}_{b,n} = (m_e/\hslash) (\epsilon_n-\mu) \boldsymbol{\Omega}_n$ which is the expression corresponding to the itinerant contribution to the orbital angular momentum derived within the \emph{modern theory} of orbital magnetization in solids \cite{Thonhauser-2011}.

While the comprehension of the band angular momentum has improved, it is the atomic contribution which is becoming more subtle and difficult to quantify. Indeed Lee et al. \cite{Lee-2026} have discussed all the problems arising when one tries to compute the atomic contributions within the \emph{modern theory}. To overcome these problems we have chosen to work with the tight binding approximation in which we choose appropriate atomic orbitals in the unquenched form, i.e. preserving the their intrinsic orbital angular momentum quantum number $m_l$.

\section{Tight binding models}

\subsection{The method}

The idea which is behind the tight binding method is to form a solution for the single particle Hamiltonian for a periodic potential $\mathcal{H}$ by using the solutions of the atomic Hamiltonian $\mathcal{H}_a$, i.e. the orbitals $\phi_l(\mathbf{r})$ with energy $\epsilon_{a,l}$. The method consists in building approximated Wannier functions by making a linear combination of the atomic orbitals $w_{n,\mathbf{k}}(\mathbf{r}) \simeq \sum_l c_{n,l}(\mathbf{k}) \phi_l(\mathbf{r})$ where $c_{n,l}(\mathbf{k})$ are normalization coefficient. The band index, $n$, is therefore related to the atomic orbital index $l$ which is representative of the atomic quantum numbers ($l = nlm$). Such combinations have not the required properties of the Wannier functions because they still contain the $\mathbf{k}$ dependence and are not orthogonal between different atomic sites. The coefficients can be determined by solving an eigenvalue problem. To find the matrix to diagonalize one employs the so called L\"owdin method and gets as a base a combination of atomic orbitals, called L\"owdin functions, sharing the same angular properties of atomic orbitals and depending on the overlap between different sites \cite{Lowdin-1950, Slater-1954}. After this operation one has to diagonalize the matrix $\mathbf{M}_{ml}+\epsilon_{a,l}\delta{ml}$ and find the eigenvalues corresponding to the band energies $\epsilon_n(\mathbf{k})$ and the eigenvectors corresponding to the $c_{n,l}(\mathbf{k})$ coefficient and therefore to the eigenstates. In the simple cases, with negligible overlap, the matrix elements correspond to the following sum over the neighboring atomic sites $\mathbf{R}_j$

\beq
M_{ml} = - \sum_{j}^{nn} \gamma_{ml,j} \exp(i\mathbf{k}\cdot \mathbf{R}_j) 
\eeq

\noindent where $\gamma_{ml,j}$ is the hopping integral

\beq
\gamma_{ml,j} = - \int_{V_r} d^3r \phi^*_m(\mathbf{r}) (\mathcal{H}-\mathcal{H}_a) \phi_l(\mathbf{r}-\mathbf{R}_j)
\eeq

\noindent where $\mathcal{H}-\mathcal{H}_a$ is the difference between the full periodic Hamiltonian and the atomic Hamiltonian. The hopping integrals depends on both the atomic quantum numbers ($l = nlm$) of both orbitals and on the distance and the position of the neighbors $\mathbf{R}_j$. A great help in the calculation is given by the Slater-Koster expressions \cite{Slater-1954} relating the hopping integral to the so called \emph{two centers} integrals. For example to describe the hopping between $d$ orbitals we will need to know only the intensity of three \emph{two centers} integrals $\gamma_{dd\sigma}$, $\gamma_{dd\pi}$ and $\gamma_{dd\delta}$. If we take the typical bandwidth rescaling as $\Delta \epsilon = 10, 1, 0.1 $ eV for $p$, $d$ and $f$ respectively, we then expect the \emph{two centers} integrals typically rescaling as 1, 0.1 and 0.01 eV.

\begin{figure}[htb]
\centering
\includegraphics[width=8cm]{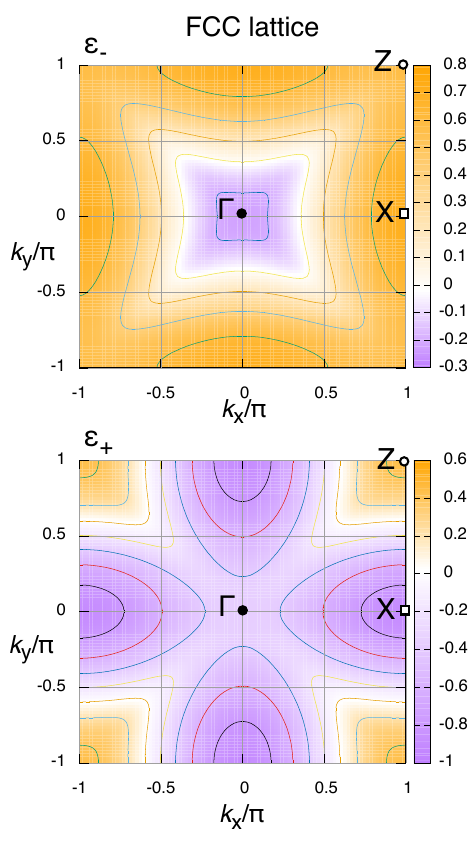}
\caption{Energy of the (+) and (-) bands of the $d$ electrons on the FCC lattice with $m_s = -1/2$ (majority electrons) at $k_z=0$. The parameters of the  tight binding model are given in the main text.} \label{FIG:epem}
\end{figure}

\begin{figure}[htb]
\centering
\includegraphics[width=8cm]{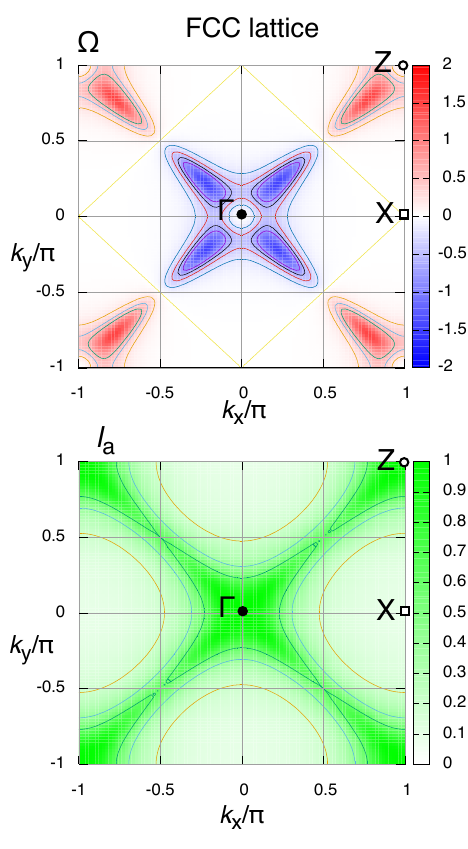}
\caption{Curvature $\Omega$ and atomic angular momentum $l_a$ for $d$ electrons on the FCC lattice with $m_s = -1/2$ (majority electrons) at $k_z=0$. The parameters of the  tight binding model are given in the main text.} \label{FIG:Omla}
\end{figure}

\subsection{The spin orbit term of the atomic Hamiltonian}

The spin orbit term of the single electron atomic Hamiltonian is 

\beq
\mathcal{H}_{a,soc} = \frac{1}{2 m_e^2 c^2} \partial_{\mathbf{r}} U_a \times \mathbf{p} \cdot \mathbf{s}
\eeq

\noindent For the central potential with $\partial_{\mathbf{r}} U_a =  \hat{e}^2 (\xi/r^3) \mathbf{r}$ where $\hat{e}^2 = e^2/(4\pi\epsilon_0)$ and $\xi$ is an effective atomic charge including the shielding effect of the other atomic electrons, we get 

\beq
\mathcal{H}_{a,soc} = \frac{\hat{e}^2}{2 m_e^2 c^2} \frac{\xi}{r^3} \mathbf{l}\cdot \mathbf{s}
\eeq

\noindent where we used $\mathbf{l} = \mathbf{r}  \times \mathbf{p}$ as the atomic orbital momentum. With atomic problems is appropriate to work with the atomic units in which the distances are measured in Bohr radius $ r_B = \hslash^2/(m_e\hat{e}^2) \simeq 52.9 \, \mbox{pm}$ and the energy is measured in Hartree $ \epsilon_h =  \hat{e}^2/r_B  \simeq 27.2 \,\, \mbox{eV}$. If we operate the Hamiltonian over unquenched atomic orbitals we get (using atomic units)

\beq
\epsilon_{soc} = \frac{1}{2} \lambda_{soc} \left<\frac{\xi}{r^3}\right> m_l m_s
\eeq

\noindent where $ \lambda_{soc} = \epsilon_h/(m_e c^2) \simeq 53.2 \times 10^{-6}$ is the dimensionless spin orbit coupling constant and $m_l$ and $m_s$ are the orbital and spin quantum numbers. The spin orbit energy depends then on the expectation value $<{\xi}/{r^3}>$ calculated for the specific atomic orbital. The coefficient is positive then the term is minimized when $\mathbf{l}$ and $\mathbf{s}$ and antiparallel. This corresponds to the third Hund's rule for atoms and we can say that, in the case of metals, the spin orbit term tends to stabilize unquenched orbitals. Coey \cite{Coey-2010} estimates the spin orbit energy scaling as 0.01, 0.1 and 1 eV for $p$, $d$ and $f$ electrons respectively.

\section{Model with two orbitals}

We consider a tight binding model with two orbitals $d_{+}$ and $d_{-}$ that in the quenched form are $d_{x}=(-d_{+}+d_{-})/\sqrt{2}$ and $d_{y} = i(d_{+}+ d_{-})/\sqrt{2}$. The matrix elements can be computed from the hopping integrals of the Slater-Koster expressions \cite{Slater-1954}. Using the relation between quenched and unquenched orbitals one can easily pass to the $d_{+}$ and $d_{-}$ basis. Take both orbitals with the same spin $m_s = -1/2$ (majority electrons) and choose a quantization direction \cite{Kontani-2007, Kontani-2013, Dowinton-2022}. To account for the spin orbit interaction we employ the unquenched basis $d_{+}$ and $d_{-}$. With just two bands the tight binding Hamiltonian is written in the standard form 

\beq
\mathcal{H} = S \mathbf{1} + \mathbf{P}\cdot\boldsymbol{\sigma}
\eeq

\noindent where $\mathbf{1}$ is the unit matrix and $\boldsymbol{\sigma}$ are Pauli matrices. The matrix elements: $S$ and the components of the vector $\mathbf{P} = X \hat{\mathbf{x}}+Y \hat{\mathbf{y}}+Z \hat{\mathbf{z}}$ are all functions of the wavevector $\mathbf{k}$. Due to the choice of the unquenched basis, the spin orbit energy contributes to the $Z$ element as $-\epsilon_{soc}$. After diagonalization we find the energy of the two bands as $\epsilon_{\pm} = S \mp P$ and their Berry curvature (in the case the spin is along $z$ and $Z$ is a constant) as 

\beq
\Omega_{\pm} = \pm \frac{1}{2} \frac{Z}{P^3} \left( \partial_{k_x} X \partial_{k_y} Y - \partial_{k_y} X \partial_{k_x} Y\right)
\eeq

\noindent (see Eq.(14) of Ref.\cite{Graf-2021} and Ref.\cite{Lee-2025}). The atomic angular momentum is 

\beq
l_{a,\pm} = \pm \frac{Z}{P}
\eeq

\noindent Both $\Omega_{\pm}$ and $l_{a,\pm}$ are the amplitudes of the vector along the quantization direction. The density $\mathcal{D}_{b,\pm}$ is calculated by means of Eq.\ref{EQ:Dbdefinitionwithvolume} which in atomic units (the angular momentum is in units of $\hslash$) is

\beq
\mathcal{D}_{b,\pm}= - \frac{1}{(2\pi)^3} \int_{v_F} \Omega_{\pm} d^3k\, . 
\label{EQ:Dbop}
\eeq

\noindent while the density $\mathcal{D}_{a,\pm}$ is given by

\beq
\mathcal{D}_{a,\pm} = \frac{1}{(2\pi)^3} \int_{\Sigma_F} l_{a,\pm} \frac{1}{\hslash v_g} d^2k 
\label{EQ:Daop}
\eeq

\noindent and the density of states $\mathcal{D}_N = \partial N/\partial \epsilon$ by 

\beq
\mathcal{D}_N = \frac{1}{(2\pi)^3} \int_{\Sigma_F}  \frac{1}{\hslash v_g} d^2k \, 
\label{EQ:DNop}
\eeq

\noindent Both the curvature and the atomic angular momentum just change from one band to the other so we can just set $\Omega = \Omega_+$ and $l_{a} = l_{a,+}$. 

\begin{figure}[htb]
\centering
\includegraphics[width=9cm]{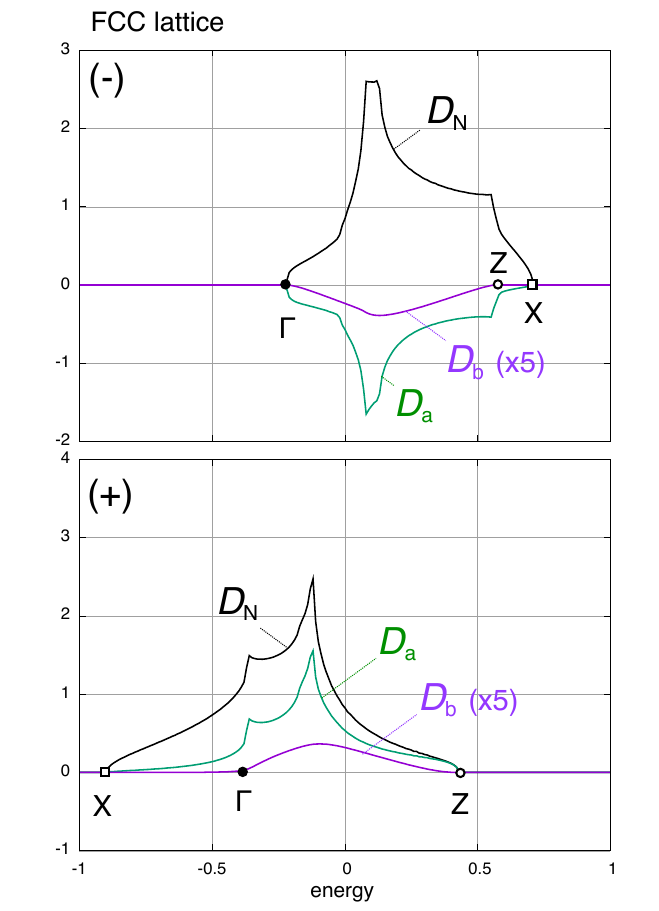}
\caption{Density of states $\mathcal{D}_N$, density of atomic angular momentum $\mathcal{D}_a$ and density of band angular momentum $\mathcal{D}_b$ as a function of the Fermi energy of the $(+)$ and $(-)$ bands $d$ electrons on the FCC lattice with $m_s = -1/2$ (majority electrons) at $k_z=0$. The parameters of the tight binding model are given in the main text.} \label{FIG:Dpm}
\end{figure}

\begin{figure}[htb]
\centering
\includegraphics[width=9cm]{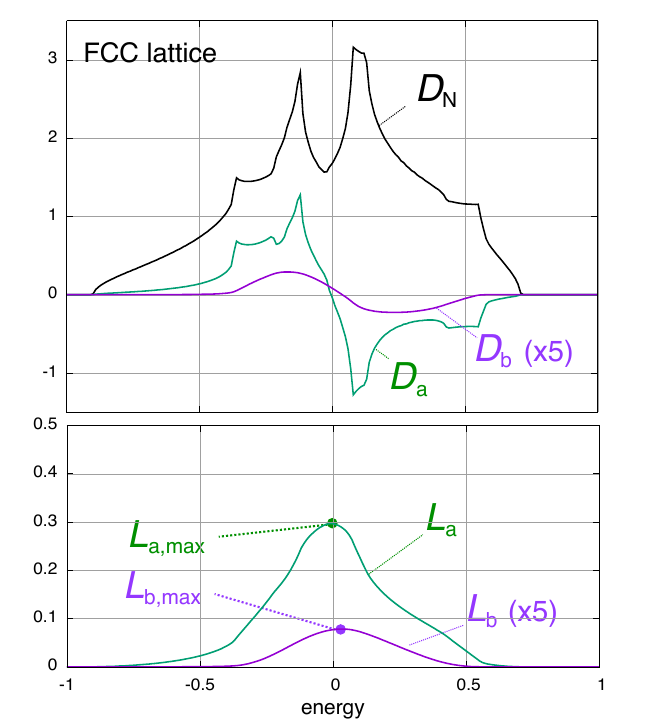}
\caption{Top. Density of states $\mathcal{D}_N$, density of atomic angular momentum $\mathcal{D}_a$ and density of band angular momentum $\mathcal{D}_b$, as a function of the Fermi energy for the two $d$ bands on the FCC lattice with $m_s = -1/2$ (majority electrons) at $k_z=0$. The parameters of the tight binding model are given in the main text. Bottom. Atomic $L_a$ and band $L_a$ angular momentum as a function of the Fermi energy.} \label{FIG:DtotalF}
\end{figure}

\section{$d$ electrons on FCC}
\label{SECTION:}

We first consider $d_{\pm}$ electrons on the FCC lattice. We consider the 12 nearest neighbors identified by the versors $\hat{\mathbf{r}}_{xy} = (1/\sqrt{2}) ( \pm 1, \pm 1, 0)$, $\hat{\mathbf{r}}_{yz} = (1/\sqrt{2}) (0, \pm 1, \pm 1)$ and $\hat{\mathbf{r}}_{zx} = (1/\sqrt{2}) (\pm 1, 0, \pm 1)$. We choose the $z$ axis as the quantization direction. The Brillouin zone of the FCC can be represented as a cube by the transformation $k_x^{\prime} = k_x/2$ in the range $[-\pi:\pi]$, $k_y^{\prime} = k_y/2$ in the range $[-\pi:\pi]$ and $k_z^{\prime} = k_z$ in the range $[-\pi:\pi]$. By dropping the prime we write the matrix elements as

\begin{multline}
S = - 8 \gamma_{a,d} \cos\left(\frac{k_z}{2}\right) \frac{1}{2}\left[ \cos\left(k_y\right) + \cos\left(k_x\right) \right] \\ + 4 \gamma_{b,d} \cos\left(k_x\right) \cos\left(k_y\right)
\end{multline}

\bea
X &=& - 8 \gamma_{a,s} \cos\left(\frac{k_z}{2}\right) \frac{1}{2} \left[ - \cos\left(k_x\right)+ \cos\left(k_y\right)  \right] \\
Y &=& - 4 \gamma_{b,s} \sin\left(k_x\right)\sin\left(k_y\right)\\
Z &=& - \epsilon_{soc}
\eea

\noindent where

\bea
\gamma_{a,s} &=& (3/4) \gamma_{dd\sigma} + (1/2) \gamma_{dd\pi} + (1/4) \gamma_{dd\delta}\\
\gamma_{a,d} &=& (3/4) \gamma_{dd\sigma} - (1/2) \gamma_{dd\pi} + (3/4) \gamma_{dd\delta}\\
\gamma_{b,s} &=& (1/2) \gamma_{dd\pi} + (1/2) \gamma_{dd\delta}\\
\gamma_{b,d} &=& (1/2) \gamma_{dd\pi} - (1/2) \gamma_{dd\delta}
\eea

\noindent The energy is $\epsilon_{\pm} = S \mp P$. If we take the special points $\Gamma = (0,0,0)$, X $=\pi (1,0,0)$ and Z $=\pi(1,1,0)$ we get

\beq
S(\Gamma)= - 8 \gamma_{a,d} + 4\gamma_{b,d}; \,\, S({\rm X}) = - 4 \gamma_{b,d} \,\,\, S({\rm Z}) = 8 \gamma_{a,d} + 4 \gamma_{b,d} 
\eeq 

\noindent and

\beq
P(\Gamma)= \epsilon_{soc}, \,\, P({\rm X}) = \sqrt{\epsilon_{soc}^2+(8 \gamma_{a,s})^2}, \,\,\, P({\rm Z}) = \epsilon_{soc}
\eeq 

\noindent As values of the parameters we choose: $\gamma_{dd\sigma}=0.1$, $\gamma_{dd\pi}=0.05$ and $\gamma_{dd\delta}=0$. Fig.\ref{FIG:epem} shows the energy with $\epsilon_{soc} = 0.075$. The band $(+)$ starts from X, crosses $\Gamma$ and ends in Z, while the band $(-)$ starts from $\Gamma$, crosses Z and ends in X. Fig.\ref{FIG:Omla} shows the curvature and the atomic orbital momentum for the same parameters. The curvature has the following analytic expression

\beq
\Omega = -\frac{4^2\gamma_{a,s}\gamma_{b,s}\epsilon_{soc}}{2P^3} \left( \cos(k_x)+\cos(k_y) \right)\left( 1+ \cos(k_x)\cos(k_y) \right)
\eeq

\begin{figure}[htb]
\centering
\includegraphics[width=9cm]{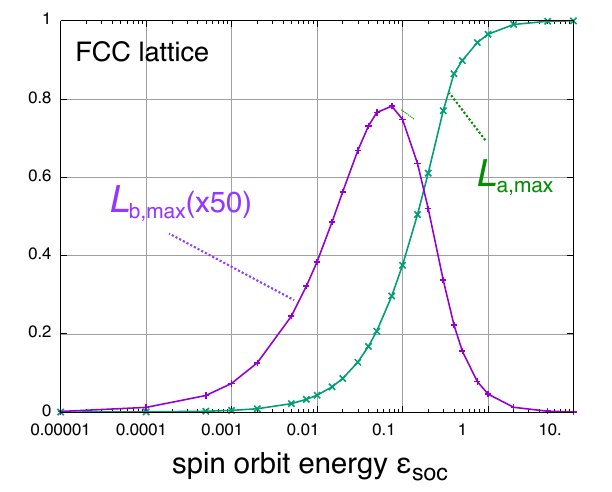}
\caption{Maximum of the atomic $L_a$ and band $L_a$ angular momentum as a function of the spin orbit coupling for $d$ electrons on the FCC lattice with $m_s = -1/2$ (majority electrons) at $k_z=0$. The parameters of the tight binding model are given in the main text.} \label{FIG:LaLbF}
\end{figure}

\noindent The curvature is definite negative around the $\Gamma$ point and definite positive around the Z points. Both $\Gamma$ and Z are critical points, i.e. the energy term $P$ tends to zero when $\epsilon_{soc}$ tends to zero. There is an odd symmetry in the exchange of $\Gamma$ and Z which assures that the integral of $\Omega$ over the whole Brillouin zone is equal to zero, i.e. each band is topologically flat even if it has a local curvature of opposite signs around the $\Gamma$ and Z points. Instead $l_a$ is definite positive, i.e. each band has an unquenched atomic angular momentum which follows the third Hund's rule: the band in which angular momentum and spin have opposite value has lower energy. It is worthwhile to notice that both $\Omega$ and $l_{a}$ are different from zero in the same regions of the Brillouin zone. The three integrals of Eqs.(\ref{EQ:Dbop}),(\ref{EQ:Daop}) and (\ref{EQ:DNop}) are performed numerically and are shown in Fig.\ref{FIG:Dpm}. Fig.\ref{FIG:DtotalF} shows the sum of the contributions of the two bands and the integrated $L_a$ and $L_b$. The maximum of these two curves occurs at a Fermi level corresponding to about the half filling of the bands. Fig. \ref{FIG:LaLbF} shows how the maximum values changes as a function of the parameter $\epsilon_{soc}$ i.e. the strength of the spin orbit coupling. While $L_{a,max}$ is monotonously increasing with $\epsilon_{soc}$ as expected, $L_{b,max}$ has a maximum at around $\epsilon_{soc}\simeq 0.075$ which is also the value used in the examples of Figs. (\ref{FIG:epem}-\ref{FIG:DtotalF}).

\begin{figure}[htb]
\centering
\includegraphics[width=9cm]{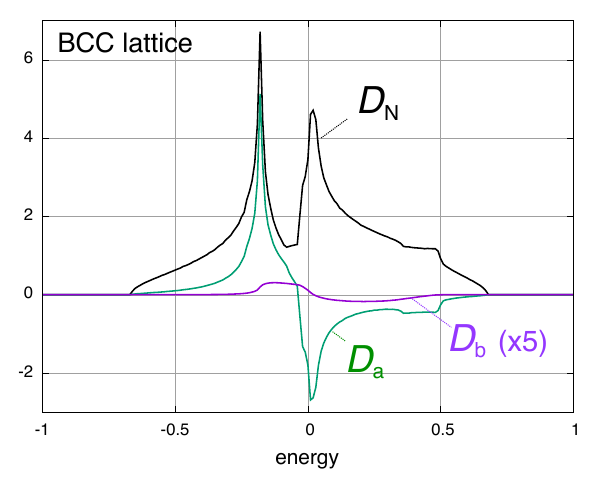}
\caption{Density of states $\mathcal{D}_N$, density of atomic angular momentum $\mathcal{D}_a$ and density of band angular momentum $\mathcal{D}_b$ as a function of the Fermi energy for the two $d$ bands on the FCC lattice with $m_s = -1/2$ (majority electrons) at $k_z=0$. The parameters of the tight binding model are given in the main text.} \label{FIG:DtotalB}
\end{figure}

\begin{figure}[htb]
\centering
\includegraphics[width=9cm]{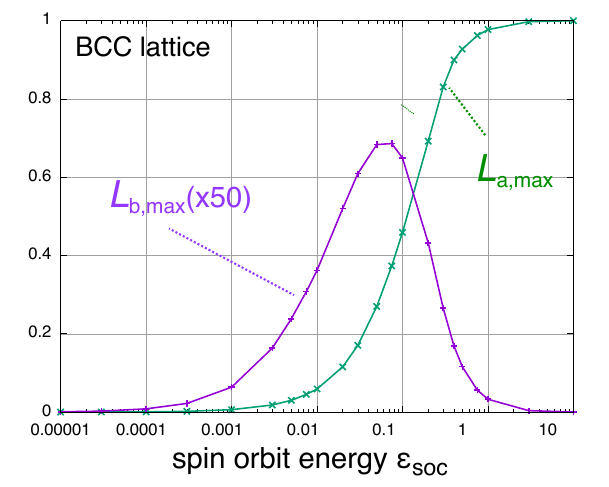}
\caption{Maximum of the atomic $L_a$ and band $L_a$ angular momentum as a function of the spin orbit coupling for $d$ electrons on the BCC lattice with $m_s = -1/2$ (majority electrons) at $k_z=0$. The parameters of the tight binding model are given in the main text.} \label{FIG:LaLbB}
\end{figure}

\section{$d$ electrons on BCC}

With the BCC lattice we follow the same approach but we have to take into account both the 8 first neighbors at $\hat{\mathbf{r}}_1 = (1/\sqrt{3}) ( \pm 1, \pm 1, \pm 1)$ and the 6 second neighbors at $\hat{\mathbf{r}}_2 = ( \pm 1, 0, 0)$, etc. with $R_2/R_1= 2/\sqrt{3}$. Also in this case we choose the $z$ axis as the quantization direction and represent the Brillouin zone of the BCC as a cube by the transformation $k_x^{\prime} = (k_x +k_y)/2$ in the range $[-\pi:\pi]$, $k_y^{\prime} = (-k_x +k_y)/2$ in the range $[-\pi:\pi]$ and $k_z^{\prime} = k_z$ in the range $[-\pi:\pi]$. By dropping the prime we write the matrix elements as

\begin{multline}
S = - 8 \gamma_{1d}  \cos\left(\frac{k_z}{2}\right) \frac{1}{2} \left[ \cos\left(k_x\right) + \cos\left(k_y\right)\right] \\ + 4 \gamma_{2d} \cos(k_x)\cos(k_y) + 4 \frac{\gamma_{2s}+\gamma_{2d}}{2} \cos(k_z)
\end{multline}

\bea
X &=& - 4 \gamma_{2s} \sin(k_x)\sin(k_y)\\
Y &=& 8 \gamma_{1s} \cos\left(\frac{k_z}{2}\right) \frac{1}{2}  \left[ - \cos\left(k_x\right) + \cos\left(k_y\right)\right]\\
Z &=& - \epsilon_{soc}
\eea

\noindent where

\bea
\gamma_{1s} &=& (1/3) \gamma_{dd\sigma,1} + (1/9) \gamma_{dd\pi,1} - (2/9) \gamma_{dd\delta,1}\\
\gamma_{1d} &=& (1/3) \gamma_{dd\sigma,1} - (2/9) \gamma_{dd\pi,1} + (4/9) \gamma_{dd\delta,1}\\
\gamma_{2s} &=&  (1/2) \gamma_{dd\pi,2} + (1/2) \gamma_{dd\delta,2})\\
\gamma_{2d} &=&  (1/2) \gamma_{dd\pi,2} - (1/2) \gamma_{dd\delta,2})
\eea

\noindent As values of the parameters we choose: $\gamma_{dd\sigma,1}=0.2$, $\gamma_{dd\pi,1}=0.1$ and $\gamma_{dd\delta,1}=0$ and $\gamma_{dd\sigma,2}=0.2$, $\gamma_{dd\pi,2}=0.05$ and $\gamma_{dd\delta,1}=0$. If we define the special points $\Gamma = (0,0,0)$, N $=\pi (1,0,0)$ and H $=\pi(1,1,0)$ then

\bea
S(\Gamma) &=& - 8 \gamma_{1d}+ 6\gamma_{2d} + 2\gamma_{2s};\\
S({\rm N}) &=& - 2 \gamma_{2d}+ 2 \gamma_{2s}\\
S({\rm H}) &=& 8 \gamma_{1d} + 6 \gamma_{2d} + 2\gamma_{2,s}
\eea

\noindent and

\beq
P(\Gamma)= \epsilon_{soc}, \,\, P({\rm N}) = \sqrt{\epsilon_{soc}^2+(8 \gamma_{1s})^2}, \,\,\, P({\rm H}) = \epsilon_{soc}
\eeq 

\noindent The two singular points are $\Gamma$ and H. The filling of the band $(+)$ starts from N crosses $\Gamma$ and terminates at H, while the filling of the band $(-)$ start at $\Gamma$, crosses H and terminates at N. It is worthwhile to notice that the expressions of P and $\Omega$ are the same as the ones of the FCC lattice. The results are therefore very similar. Fig.\ref{FIG:DtotalB} shows the sum of the contributions for the two bands and the integrated $L_a$ and $L_b$. The maximum of these two curves occurs at e Fermi level corresponding to about the half filling of the bands. Fig. \ref{FIG:LaLbB} shows how the maximum values changes as a function of the parameter $\epsilon_{soc}$ i.e. the strength of the spin orbit coupling. 

\section{Conclusions}
\label{SECTION:}

In this paper we have considered two band tight binding models with $d_{\pm}$ atomic orbitals with the same spin $m_s$ =-1/2 (majority electrons) on FCC and BCC lattices with the aim to compute the densities of the atomic, $\mathcal{D}_a$, and band, $\mathcal{D}_b$, orbital angular momentum. $\mathcal{D}_b$ is an important quantity because it is directly related to the spontaneous transverse conductivity and is given by integral of the Berry curvature over the Fermi volume. With only two orbitals we are able to derive analytic expressions for both the Berry curvature and to the orbital angular momentum \cite{Basso-2026, Burgos-2024, Graf-2021}. The results show that the hybridization between the two orbitals $d_{+}$ and $d_{-}$ give rise to $\mathcal{D}_a$ and $\mathcal{D}_b$ with the same signs in the same regions of the energy spectrum and that $l_a$ and $l_b$ both follow the Hund's rule, i.e. states satisfying the spin orbit coupling are fonud at lower energy. It should be noted that the presence of the spin orbit term $\epsilon_{soc}$ is essential to obtain unquenched orbitals giving rise to a non zero atomic orbital momentum, $\mathcal{D}_a$, and that the additional presence of a non zero $\gamma_{bs}$ (for FCC) or $\gamma_{2s}$ (for BCC) coefficients gives a non zero Berry curvature and a non zero band orbital momentum $\mathcal{D}_b$. As a main result we find that the Berry curvature and the band angular momentum display a maximum as a function of the spin orbit coupling strength. This fact can be the basis of recipes for the possible maximization of the transverse transport effects by electronic band structure tailoring.


This research received funding from the Italian Research Project of Relevant National Interest (PRIN) Project Xverse TEC, Transverse thermoelectric energy conversion, Grant No. 2022LLWM5F

\bibliographystyle{unsrt}
\bibliography{00_Band.bib}
\end{document}